\documentclass{article}

\usepackage{microtype}
\usepackage{graphicx}
\usepackage{subcaption}
\usepackage{booktabs} 

\usepackage[hyperfootnotes=false]{hyperref}

\usepackage[preprint]{icml2026}

\hypersetup{pdfsubject={Preprint}}
\newcommand{\kvAuthor}[2]{%
  \mbox{\textbf{#1}\textsuperscript{#2}}\addtofullauthorlist{#1}%
}
\makeatletter
\renewcommand{\printAffiliationsAndNotice}[1]{%
  \par\vspace{4pt}{\normalfont\small #1\par}%
  \global\icml@noticeprintedtrue
}
\makeatother

\usepackage{amsmath}
\usepackage{amssymb}
\usepackage{mathtools}
\usepackage{amsthm}

\usepackage[capitalize,noabbrev]{cleveref}

\theoremstyle{plain}
\newtheorem{theorem}{Theorem}[section]
\newtheorem{proposition}[theorem]{Proposition}

\theoremstyle{definition}

\theoremstyle{remark}

\icmltitlerunning{Loose Bounds Move Bytes}

\newif\ifshowappendix
\showappendixfalse
\newcommand{\appref}[2]{\ifshowappendix\ref{#1}\else#2\fi}

\begin{document}
\raggedbottom
\twocolumn[
  \icmltitle{Loose Bounds Move Bytes: Certifying Quantized KV Cache Reads}
  \begin{icmlauthorlist}
    \large
    \kvAuthor{Yubo Gao}{1,2}\quad
    \kvAuthor{Junyan Zhang}{1,2}\quad
    \kvAuthor{Hong Chen}{1,2}\quad
    \kvAuthor{Yujie Bai}{3}\\
    \kvAuthor{Haotian Wu}{4}\quad
    \kvAuthor{Yibo Yan}{1,2}\quad
    \kvAuthor{Xuming Hu}{1,2\textdagger}
    \printAffiliationsAndNotice{%
      \textsuperscript{1}The Hong Kong University of Science and Technology (Guangzhou)\\
      \textsuperscript{2}The Hong Kong University of Science and Technology\\
      \textsuperscript{3}Taiyuan University of Technology\quad
      \textsuperscript{4}Nanyang Technological University\\
      \textsuperscript{\textdagger}Corresponding author.%
    }
  \end{icmlauthorlist}
  \icmlkeywords{KV cache, quantization, attention, runtime certification}
  \vskip 0.10in
]

\begin{abstract}
Quantizing the key--value (KV) cache reduces GPU memory use. A conservative runtime certificate can still force the decoder to fetch original keys and values for reads whose attention error already meets the tolerance. Our method, KeyWi, stores signed coefficients along directions selected from prefill queries. It bounds rounding and omitted components separately to obtain logit-error intervals valid for any current query in real arithmetic. In free generation on LongBench and RULER, KeyWi certifies more reads than the band-norm witness under the same quantizer and certificate. Both models restore substantially less data and finish sooner on average. Most answer scores remain close to the baseline, but both models score lower on common-word extraction at the longest RULER context. The execution gains and the quality loss illustrate what a tighter local certificate can accomplish and where answer quality must be measured separately.
\end{abstract}

\section{Introduction}\label{sec:introduction}
Quantizing the key--value (KV) cache reduces GPU memory use \citep{liu2024kivi}. To enforce a local attention-error tolerance, a runtime certificate checks each compressed read and restores the original keys and values from CPU memory when it cannot certify the read \citep{wei2026witcert}. A loose bound can reject reads that already meet the tolerance, copying the same cache entries repeatedly within one request.

\begin{figure*}[t]
\centering
\includegraphics[width=\textwidth]{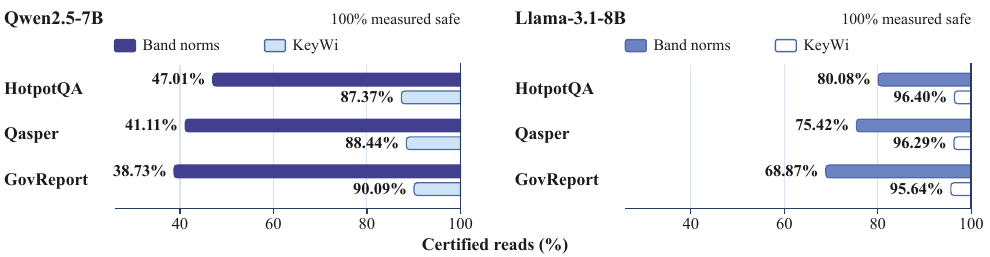}
\caption{\textbf{Certification gaps by task.} On the same 40 fixed-state LongBench requests per model (16 HotpotQA, 16 Qasper, and eight GovReport), all observed shared-KV-head groups met the measured local attention-TV tolerance $\tau=0.05$. Each bar spans from the task-level, request-averaged certification rate to the 100\% measured-safe reference. Shorter bars indicate fewer uncertified reads.}
\label{fig:motivation}
\end{figure*}

On fixed states from Qwen's GovReport requests, measured attention error meets the tolerance for every observed read group. The band-norm witness leaves most groups uncertified, while KeyWi certifies most of them (Figure~\ref{fig:motivation}). A norm witness assumes possible alignment with the query, so even nearly orthogonal residuals with small logit errors can go uncertified.

We introduce \textbf{KeyWi}, a witness that stores signed residual coefficients along directions selected from prefill queries. The current query and the stored coefficients define a signed logit-error center. Separate norm bounds cover coefficient rounding and omitted directions. Containment holds in real arithmetic for any query when these bounds are valid. Selecting directions that remain relevant at decode time can tighten the intervals. The witness fits within the 16-band norm budget on the tested prefixes. Both witnesses use the same attention certificate, and accepted reads use the original quantized logits.

We first hold queries and residuals fixed on LongBench \citep{bai2024longbench}. KeyWi improves certification across all model--task pairs. Keeping the states fixed lets us isolate the role of direction selection and of the signed center.

In free generation on LongBench and RULER \citep{hsieh2024ruler}, the tighter witness reduces aggregate restoration traffic and end-to-end time relative to Band norms. It also restores less data than a rank-matched witness using offline directions. The timing comparison against that control is inconclusive.

Restoration decisions can change later states and outputs. Most free-generation scores stay close to Band norms, with a drop on common-word extraction at the longest RULER context for both models.

\section{Related Work}\label{sec:related}

\paragraph{What the cache represents.}
KIVI exploits the different distributions of keys and values by quantizing keys per channel and values per token \citep{liu2024kivi}. KVQuant stores outliers separately \citep{hooper2024kvquant}, while RotateKV uses rotations to spread their magnitudes across channels \citep{su2025rotatekv}. A separate line of work reduces the dimension of the stored states. Palu uses low-rank projections within layers \citep{chang2025palu}, and xKV shares a low-rank subspace across layers \citep{chang2026xkv}. These designs determine the representation available to later attention reads.

Mixed-precision methods allocate that representation's bit budget at different granularities. KVTuner searches offline for key and value bit widths at each layer \citep{li2025kvtuner}. MixKVQ combines the mean absolute query activation of a key channel with its quantization step size. It uses that score to assign the channel to one of three precision tiers \citep{zhang2026mixkvq}. Both MixKVQ and KeyWi exploit the fact that a query makes some error directions more consequential than others. MixKVQ uses this information to set key precision. KeyWi fixes the quantizer, uses prefill queries to select a residual summary, and uses the current query to certify a particular compressed read.

\paragraph{Residual correction and certification.}
GEAR adds low-rank and sparse terms to reduce key and value reconstruction error \citep{kang2024gear}. QuantWM projects key residuals onto a subspace estimated from historical queries and uses the projections to correct attention logits in video world models \citep{zhao2026quantwm}. QJL uses a randomized sign sketch to estimate inner products \citep{zandieh2025qjl}, and TurboQuant applies this estimator to the residual of an initial quantizer to obtain an unbiased inner-product estimate \citep{zandieh2026turboquant}. KeyWi uses signed projections to narrow the set of possible logit errors. The norm bounds cover the remaining uncertainty, and a certified read uses the original compressed logits.

WitCert shares the goal of bounding local attention TV before deciding whether to use a compressed read \citep{wei2026witcert}. Its deterministic witness stores residual norms over RoPE-aligned bands. At read time it combines these norms with the corresponding query norms to form symmetric logit-error intervals. KeyWi uses part of the storage budget for signed projections and separately bounds rounding and omitted components. When the selected directions capture more of the current query, a smaller share of that query probes the omitted residual. The certificate can loosen as queries drift, while the omitted component remains covered. Our Band norms baseline adapts WitCert's deterministic witness within a shared quantizer, probability certificate, and restoration policy. This comparison isolates the effect of the stored residual information.

\paragraph{Which cache entries to access.}
H$_2$O and SnapKV select entries using decode and prompt attention, respectively \citep{zhang2023h2o,li2024snapkv}. NestedKV scores prompt keys against global, block-level, and recent anchors, then uses these scores and head-specific budgets to decide which entries to evict before decoding \citep{chen2026nestedkv}. StreamingLLM keeps initial and recent tokens \citep{xiao2024streamingllm}, while RefreshKV periodically revisits the full cache \citep{xu2025refreshkv}. For the current query, Quest ranks pages by key extrema \citep{tang2024quest}, ShadowKV selects and reconstructs entries from compact keys \citep{sun2025shadowkv}, and VestigeKV uses projected keys and residual bounds to screen archived rows in NoPE-MLA \citep{fan2026vestige}. KeyWi bounds how quantized keys change attention on the current read.

FlexGen schedules tensor transfers across memory tiers \citep{sheng2023flexgen}. SpeCache uses the same broad division of low-bit GPU storage and full-precision CPU backing as KeyWi \citep{jie2025specache}. Its speculative query predicts which K/V pairs the next decoding step is likely to need, allowing it to prefetch those pairs. KeyWi makes a decision for the query already in hand. If the local TV certificate passes for all query heads sharing the KV head, the read proceeds without fetching the originals. Otherwise the decoder restores that head's current K/V prefix for the read.

\section{Method}\label{sec:method}

\begin{figure*}[t]
\centering
\includegraphics[width=\textwidth]{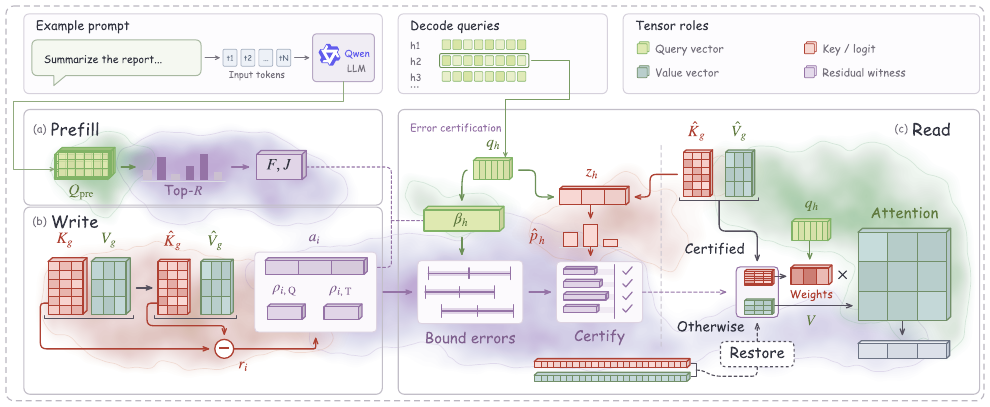}
\caption{KeyWi at compression and read time. (a) Prefill queries select a dictionary $F$ and a set of directions $J$ for each layer and KV head. (b) The witness stores signed residual coefficients and bounds for rounding and omitted directions. (c) The current query sets the signed center and gives the interval radius in Equation~\eqref{eq:interval}. If any query head in the group fails certification, the decoder restores the group's original K/V prefix for that read. Certified reads use the compressed logits shown in the upper path.}
\label{fig:method}
\end{figure*}

KeyWi stores a compact description of each key residual while the original key is available. A later query uses that description to bound the error before fetching the original cache. Figure~\ref{fig:method} shows the three stages: choosing directions at prefill, encoding residuals when keys enter the compressed cache, and certifying each read.

\subsection{Certification Target}\label{sec:target}

We compare two attention distributions at the same decoding step. Both use the current query and the same execution history. One reads reconstructed keys. The other uses the original keys saved when this execution wrote the cache. Queries and keys are in post-RoPE coordinates \citep{su2024roformer}.

In scaled dot-product attention \citep{vaswani2017attention}, replacing a reconstructed key with the original shifts its logit by the scaled inner product of the query and the key residual. This residual is the original key minus its reconstruction. Write $v$ for the compressed attention distribution and $p$ for the distribution after adding the logit offsets and applying softmax.

\begin{samepage}
We measure the change by total variation (TV):
\begin{equation}
\operatorname{TV}(p,v)=\tfrac12\|p-v\|_1 .
\label{eq:target}
\end{equation}
\end{samepage}
TV measures how much attention mass moves between positions. This comparison fixes the query and history even if an independent BF16 rollout would have reached a different state. The certificate therefore controls the contribution of key reconstruction to this read's attention weights. The value vectors used to form the attention output can also be quantized, and later queries depend on the states produced by earlier reads.

The GPU holds the compressed cache, and pinned CPU memory holds the original K/V. Before a read, the decoder tries to establish that the TV upper bound is within the tolerance. A loose bound can trigger a transfer even when the actual error is small. The \emph{residual witness} is the information stored at cache-write time so the decoder can bound the error before fetching the original keys.

\subsection{Choosing Which Residual Directions to Store}

The band-norm baseline stores one residual norm per band, with paired RoPE coordinates kept together \citep{wei2026witcert}. It must allow for the query and residual to align within each band, even when they are nearly orthogonal. KeyWi uses part of its budget for signed residual coefficients. They resolve part of the inner product, while two norms cover the remaining error.

We pool prefill queries from all query heads that share a KV head so the same residual coefficients can serve the whole group. The original axes preserve a sparse selection in the key coordinates. An orthogonal Walsh dictionary offers a second basis when those axes spread the query energy across many coordinates. Restricting the choice to these two dictionaries avoids fitting a dense basis at prefill, and the Walsh option can be evaluated with a fast transform. Both choices use the same coefficient budget.

\begin{samepage}
In dictionary $F$, we score direction $j$ by its mean query energy:
\begin{equation}
E_{F,j}=\frac{f}{M}\sum_{t=1}^{M}
               \bigl[(Fq^{(t)})_j\bigr]^2 .
\label{eq:energy}
\end{equation}
\end{samepage}
Here $M$ counts the pooled queries, and $f$ corrects for the dictionary's scale. The identity needs no correction. For the Walsh transform used here, the correction factor is the head dimension. This gives both dictionaries the same total query energy.

We keep the highest-energy directions in each dictionary, up to the coefficient budget. We select the dictionary whose retained directions capture the most energy and freeze it and its index set $J$ before decoding. This minimizes the average squared prefill-query norm outside the selected set. At read time, that component of the current query weights the omitted residual. The selection score targets uncertainty in the omitted directions. It can be computed before later queries arrive and requires only the prefill queries. A later query that points outside the selected directions can give a wider interval. The residual norms still bound its error, so a poor choice affects how often the certificate passes.

\subsection{Constructing Logit-Error Intervals}

At cache write, we transform each key residual into the selected dictionary and store the retained coefficients in FP16. Two scaled norm bounds cover rounding in the retained coefficients and the residual in all omitted directions. We compute both bounds while the original key is available.

At read time, we transform the current query to $\beta=Fq$. The center is its dot product with the stored coefficients over the selected directions, scaled by $sf$. Here $s$ is the reciprocal square root of the head dimension.

\begin{samepage}
Write $\rho_{i,Q}$ and $\rho_{i,T}$ for the rounding and omitted-residual bounds. The radius weights each by the matching part of the query:
\begin{equation}
c_i=s\sqrt f\left(\|\beta_J\|_2\rho_{i,Q}
                    +\|\beta_{J^c}\|_2\rho_{i,T}\right).
\label{eq:interval}
\end{equation}
\end{samepage}
The interval extends one radius on either side of the signed center. Here $J^c$ denotes the omitted directions. When the current query lies entirely in the selected subspace, the second term vanishes even if the omitted residual is large. If the query is mostly outside the selected directions, the omitted-residual term carries most of the uncertainty and the signed center can be small. Separating the two norms lets the current query weight these two sources of uncertainty independently. Keys still held at original precision have point intervals at zero.

\begin{proposition}[Any-query residual containment]\label{prop:containment}
With valid norm upper bounds for rounding and omission, the interval contains the logit error for every current query in real arithmetic.
\end{proposition}

After subtracting the signed center, the remaining error is the sum of the query's inner products with the rounding error and omitted residual, scaled by the transform normalization and attention scale. Bounding these complementary terms separately with Cauchy--Schwarz gives Equation~\eqref{eq:interval}. Storing the coefficients at higher precision can shrink the rounding term, while retaining more directions can shrink the omitted term. The proof applies to each query, including queries that depend on earlier outputs and restoration decisions.

\subsection{Certifying the Attention Read}

Attention responds to differences between logits. If two keys have the same logit error, that error leaves their relative weight unchanged. A bound that knows only the magnitudes still has to allow one logit to move up and the other down. A signed center can keep both intervals on the same side of zero and rule out those opposite shifts. This is one way to tighten the certificate while leaving the compressed logits used for attention intact. The benefit comes from excluding combinations of logit shifts that a magnitude-only bound must allow. Since softmax cancels a common shift, such combinations can matter more than the absolute size of an individual error. The signed center makes that distinction available to the certificate. When the centers differ, the bound still accounts for their effect on the relative logits. For example, two keys with large but nearly equal shifts retain almost the same attention ratio. Shifts in opposite directions can change that ratio even if both shifts are known precisely. The probability bounds account for both effects by comparing the interval endpoints across competing keys.

\begin{samepage}
To bound each attention probability, we pair that position's smallest logit error with the largest errors at the other positions. Reversing these choices gives the upper bound \citep[Section~2.1]{wei2023softmax}:
\begin{equation}
\begin{split}
L_i &= \frac{v_i e^{\ell_i}}
 {v_i e^{\ell_i}+\sum_{j\ne i} v_j e^{u_j}},\\[2pt]
U_i &= \frac{v_i e^{u_i}}
 {v_i e^{u_i}+\sum_{j\ne i} v_j e^{\ell_j}} .
\end{split}
\label{eq:softmax-extrema}
\end{equation}
\end{samepage}
Each logit error ranges from $\ell_i$ to $u_i$. The same query can couple errors across positions. The extrema in Equation~\eqref{eq:softmax-extrema} bound each coordinate separately, so there need not be one perturbation that attains them all. Probability conservation still makes the total increase equal the total decrease for any actual perturbation. Bounding the two totals separately lets the certificate use whichever bound is tighter. A loose upper bound on one position's gain can thus be offset by tighter bounds on how much mass the remaining positions can lose.

\begin{samepage}
With $[x]_+$ denoting the positive part, we can take the tighter of the two bounds on moved mass:
\begin{equation}
B_{\mathrm{coord}}
=\min\left\{\sum_i[v_i-L_i]_+,\,\sum_i[U_i-v_i]_+\right\}.
\label{eq:coordinate}
\end{equation}
\end{samepage}
We take the minimum of this coordinate bound and the base ensemble. The base ensemble includes a range bound, which ignores a common shift but can be loosened by one uncertain position with little attention mass. The coordinate bound accounts for that position's probability. The minimum is valid because every branch bounds the same TV. Both witnesses use this full certificate and the same numerical safeguards. Accepted reads use the compressed logits.

\subsection{Shared-Head Decision and Cost}\label{sec:execution}

In grouped-query attention \citep{ainslie2023gqa}, query heads that share a KV head also share its stored witness. Each head computes its own certificate with its current query. The group uses the compressed cache only if all heads' upper bounds meet the tolerance. Otherwise the decoder restores the group's full K/V prefix from pinned CPU memory for this read. It certifies later reads again. A rejection is a decision about the current group's queries, so the same prefix can pass on a later step. When a group fails repeatedly, its prefix is copied repeatedly. This can make the total restored payload exceed the size of the cache, and certifying a read late in a long request can save more bytes than certifying an early read.

At rank 13, the witness stores 13 coefficients and two norm bounds in FP16, for 30 bytes per compressed key. The 16-band baseline uses 32 bytes. KeyWi also uses 21 shared bytes per layer and KV head for the dictionary and selected indices. On the evaluated prefixes with at least 128 compressed positions, the per-key savings cover that metadata. This is nominal serialized witness storage. Quantizer metadata, the exact tail, CPU backing, and workspaces are accounted for separately.

Each center takes a dot product over the retained directions. Once the query norms are available, the remaining work grows linearly with prefix length. Each coordinate-bound denominator subtracts its own term from one of two precomputed sums. The Walsh dictionary also needs a fast query transform. Certification runs on every read, so we time complete requests.

The implementation computes residuals and certificates in FP64, rounds the stored norm bounds outward to FP16, and adds numerical guards. It rejects reads with nonfinite coefficients or norms. The guarantee is for real arithmetic with valid norm upper bounds.

\section{Experiments}\label{sec:experiments}

\subsection{Experimental Setup}

\paragraph{Models and evaluation cohorts.}
We evaluate Llama-3.1-8B-Instruct \citep{grattafiori2024llama} and Qwen2.5-7B-Instruct \citep{qwen2024} with BF16 weights and batch size one. The fixed-state study shares queries and residuals across witnesses on 40 LongBench requests per model. The 150 timed requests per model form a predefined subset of the 1,500 quality inputs. The full cohort supplies more observations per task to assess answer quality alongside the execution measurements.

\newpage

\paragraph{Evaluation inputs.}
We time 20 requests per LongBench task and five per RULER task and length. The quality set has 200 each for HotpotQA \citep{yang2018hotpot}, Qasper \citep{dasigi2021qasper}, and GovReport \citep{huang2021govreport}, and 50 per task and length for six RULER tasks at 8K, 16K, and 32K. LongBench inputs are middle-truncated to 8,192 tokens before chat formatting. RULER budgets include the formatted prompt and reserved generation tokens. The benchmarks had prior development exposure. We reuse 144 scores from identical settings and rerun all timings.

\paragraph{Shared execution settings.}
Band norms uses 16 FP16 norms over RoPE-aligned bands. KeyWi uses 13 signed coefficients and two FP16 norms within the same nominal budget, including shared metadata on the evaluated prefixes. Both use a KIVI-style 8-bit quantizer with per-channel keys, per-token values, groups of 32, and a 128-token exact tail. They share the certificate, workspace, host-side gate, and restoration policy. Local TV tolerance is 0.05 unless stated otherwise.

\paragraph{Timing and uncertainty.}
On A800 GPUs, each witness runs one free rollout and four matched replays per request in each of two sessions after loading and warmup. Replays fix tokens to an ordinary 8-bit rollout. We average repetitions within requests, then pool read counts for certification and give requests equal weight for payload and time. The expanded evaluation uses 10,000 paired source-cluster bootstrap draws, linking related inputs across models and lengths. Fixed-state intervals use 4,000 paired task-stratified request resamples.

\paragraph{Generation protocol.}
LongBench uses greedy decoding with EOS stopping and caps of 32 tokens for HotpotQA, 128 for Qasper, and 512 for GovReport. Matched replay fixes the token sequence and decode length. In free generation methods can stop at different steps.

\paragraph{What the timer covers.}
We time the controller through detokenization and cleanup. Loading, warmup, offline calibration, and scoring are excluded. Restoration traffic counts the cumulative host-to-device payload of original K/V.

\paragraph{Workload and source units.}
Each model has 21 quality cells. A cell is a LongBench task or a RULER task at one context length. For RULER QA, distinct prompts can share a source article. The paired bootstrap keeps those prompts together and preserves the evaluation mix across tasks, models, and lengths. The quality comparisons use all 1,500 inputs per model, including the requests used for timing. Every workload is represented in the timing subset. Its overall mean describes this particular mix of tasks and context lengths, which can change in a serving deployment.

\twocolumn[
{\begin{minipage}{\textwidth}
\centering
\captionsetup{type=table}
\caption{\textbf{Certification and execution cost across workloads.} All rows use free generation. Each RULER length pools six tasks with five requests each. Overall pools all 150 requests per model. Band denotes the 16-band norm witness. Certification pools shared-head reads. Restored K/V and time are per-request means. Bold marks the better point estimate for each workload, model, and metric.}
\label{tab:execution}
\centering
\begingroup
\setlength{\tabcolsep}{2pt}
\begin{tabular*}{\textwidth}{@{\extracolsep{\fill}}lr*{6}{rr}@{}}
\toprule
\multicolumn{2}{@{}l}{Evaluation} & \multicolumn{6}{c}{Llama-3.1-8B-Instruct} & \multicolumn{6}{c}{Qwen2.5-7B-Instruct} \\
\cmidrule(r){1-2}\cmidrule(lr){3-8}\cmidrule(l){9-14}
\raisebox{-.75\ht\strutbox}[0pt][0pt]{Workload} & \raisebox{-.75\ht\strutbox}[0pt][0pt]{$n$}
   & \multicolumn{2}{c}{Certified (\%)} & \multicolumn{2}{c}{Restore (GB)} & \multicolumn{2}{c}{Time (s)}
   & \multicolumn{2}{c}{Certified (\%)} & \multicolumn{2}{c}{Restore (GB)} & \multicolumn{2}{c}{Time (s)} \\
\cmidrule(lr){3-4}\cmidrule(lr){5-6}\cmidrule(lr){7-8}\cmidrule(lr){9-10}\cmidrule(lr){11-12}\cmidrule(l){13-14}
 & & Band & KeyWi & Band & KeyWi & Band & KeyWi & Band & KeyWi & Band & KeyWi & Band & KeyWi \\
\midrule
\multicolumn{14}{@{}l}{\textit{LongBench}}\\
HotpotQA & 20 & 78.46 & \textbf{95.80} & 1.12 & \textbf{0.22} & \textbf{1.318} & 1.403 & 43.13 & \textbf{84.96} & 1.08 & \textbf{0.28} & \textbf{1.047} & 1.098 \\
Qasper & 20 & 71.99 & \textbf{95.73} & 4.47 & \textbf{0.66} & 2.113 & \textbf{2.030} & 39.29 & \textbf{86.72} & 1.94 & \textbf{0.40} & 1.149 & \textbf{1.146} \\
GovReport & 20 & 70.09 & \textbf{95.87} & 135.23 & \textbf{19.03} & 34.863 & \textbf{33.744} & 38.71 & \textbf{88.85} & 114.76 & \textbf{20.77} & 29.778 & \textbf{28.342} \\
\addlinespace[2pt]
\multicolumn{14}{@{}l}{\textit{RULER}}\\
8K & 30 & 81.37 & \textbf{95.93} & 5.92 & \textbf{1.30} & \textbf{2.959} & 2.998 & 44.80 & \textbf{84.61} & 9.94 & \textbf{2.68} & 3.085 & \textbf{2.977} \\
16K & 30 & 80.44 & \textbf{95.00} & 11.88 & \textbf{3.01} & 4.685 & \textbf{4.657} & 41.50 & \textbf{82.60} & 21.06 & \textbf{6.19} & 4.533 & \textbf{4.188} \\
32K & 30 & 78.55 & \textbf{93.79} & 27.27 & \textbf{7.87} & 10.332 & \textbf{9.980} & 40.09 & \textbf{81.16} & 48.55 & \textbf{15.31} & 9.180 & \textbf{8.202} \\
\midrule
\textbf{Overall} & 150 & 72.33 & \textbf{95.66} & 27.79 & \textbf{5.09} & 8.701 & \textbf{8.484} & 39.69 & \textbf{87.04} & 31.61 & \textbf{7.70} & 7.623 & \textbf{7.151} \\
\bottomrule
\end{tabular*}
\endgroup
\end{minipage}}
\par\vspace{8pt}
]

\subsection{Certification and Execution Cost}

On both models, KeyWi certifies more reads, reduces restoration traffic, and shortens the mean free-generation request relative to Band norms (Table~\ref{tab:execution}). Qwen gains more in certification and mean request time, while Llama sees the larger proportional reduction in restored traffic. Mean request time also falls under matched replay, where both methods replay the same token sequence. The speedup persists with the token sequence and stopping point fixed.

Restoration traffic falls across workloads, but the time saved depends on where the request spends its time (Figure~\ref{fig:execution-tradeoff}). HotpotQA slows on both models mainly because prefill takes longer. After prefill, Llama saves time and Qwen changes little. On multi-query retrieval at the longest context, both models restore less data and finish sooner. Prefill can offset the savings from fewer restorations.

\subsection{Witness Controls in Execution}\label{sec:witness-execution}

The static witness fixes its directions using prefill queries from SQuAD training articles disjoint from evaluation sources \citep{rajpurkar2016squad}. Selecting directions for each request reduces restoration further on both models. Both selection strategies retain the same number of coefficients. The free-generation timings do not establish an advantage for either selection strategy. With matched tokens, the static witness has a slight advantage on Llama, and the comparison remains inconclusive on Qwen.

Sign-aware bands moves nearly the same volume as KeyWi on Llama yet takes longer. On Qwen it restores more data and also runs slower. Most of the gap appears after prefill, when even a certified read incurs the cost of evaluating the witness. Restoration traffic alone misses the cost of computing the certificate, which recurs throughout decoding even when no original keys or values need to be fetched.

\newpage

{\begin{minipage}{\columnwidth}
\centering
\captionsetup{type=figure}
\includegraphics[width=\linewidth]{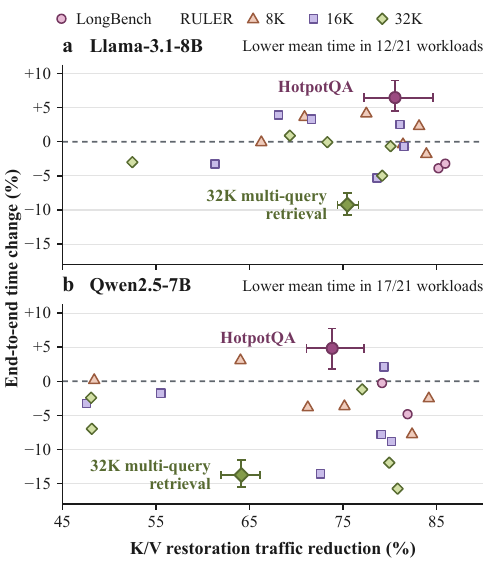}
\caption{\textbf{K/V restoration traffic and end-to-end request time.}
Each point is a LongBench task or a RULER task at one length, from 150 free-generation requests per model. Both axes compare KeyWi with Band norms. Below zero, requests are faster on average. Horizontal and vertical bars give paired 95\% source-cluster bootstrap intervals for traffic and time, respectively, on the labeled workloads.}
\label{fig:execution-tradeoff}
\end{minipage}}

\paragraph{Workload-level and pooled time.}
The panel totals give each workload equal weight. The Overall row of Table~\ref{tab:execution} pools requests, so workloads with longer baseline times carry more weight in the percentage change. The plot makes the exceptions visible. Some workloads restore less data yet still take longer.

\twocolumn[
{\begin{minipage}{\textwidth}
\centering
\captionsetup{type=figure}
\centering
\includegraphics[width=\textwidth]{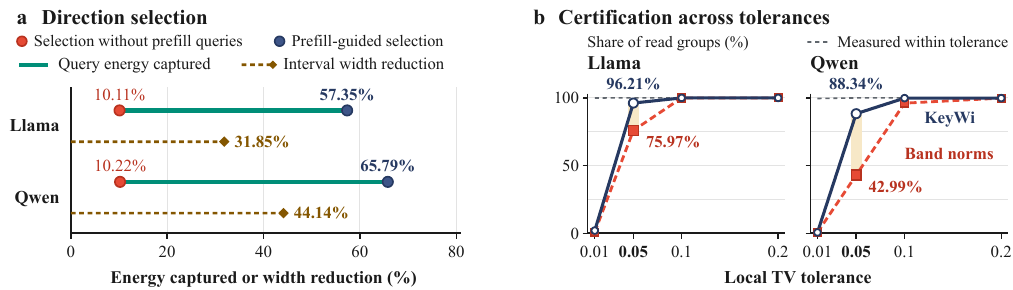}
\caption{\textbf{Direction selection and certification on 40 fixed-state LongBench requests per model.}
(a) The solid segment connects the fractions of squared decode-query norm captured by the 13 directions selected with and without prefill queries. The dotted segment shows the percentage reduction in attention-weighted interval width relative to selection without prefill queries. We compute the reduction within each request and then average across requests.
(b) The gray line shows the measured share of read groups within each local TV tolerance. Rates give each request equal weight.}
\label{fig:direction-diagnostics}
\end{minipage}}
\par\vspace{8pt}
]

\subsection{Fixed-State Diagnostics}

At the operating tolerance, measured attention error meets the requirement on every observed read group. KeyWi certifies more in every model--task pair (Figure~\ref{fig:motivation}). The aggregate gain is larger on Qwen. Some reads accepted by Band norms are rejected by KeyWi, so the two sets of accepted reads overlap without one containing the other. Because both witnesses see the same queries and residuals, this comparison isolates their certification decisions.

\paragraph{Choice of directions.}
Figure~\ref{fig:direction-diagnostics}a compares prefill-guided selection with a deterministic hash. Both use the same basis, coefficient budget, and interval construction. Prefill-guided directions capture more of the current query, leaving a smaller component to weight the omitted residual. Both models use the original-coordinate basis in this cohort. For every request, selection with prefill queries captures more energy, narrows mean intervals, and improves certification on later decode queries.

\paragraph{Tolerance sensitivity.}
At the strictest tolerance, measured error is usually within bounds, but both witnesses certify few reads and Band norms is marginally ahead on Qwen (Figure~\ref{fig:direction-diagnostics}b). KeyWi closes much more of the gap at the operating tolerance. At looser tolerances, Band norms already accepts almost every read. The fixed-state comparison weights requests equally, while execution pools read decisions. Short and long requests therefore contribute equally to the fixed-state comparison, whereas a request that triggers more reads contributes more to the execution rate.

A failed certificate leaves the actual error unclassified. At strict tolerances, the gap between measured and certified reads shows how much slack the bound can introduce. At loose tolerances, few additional reads remain to be certified. This sweep holds the reads fixed. Changing the tolerance during decoding could also change the trajectory.

\newpage

{\begin{minipage}{\columnwidth}
\centering
\captionsetup{type=table}
\caption{\textbf{Fixed-state witness ablations.} Certification rates average 40 requests per model at a TV tolerance of 0.05. B/key excludes shared metadata. Bold marks the best rate per model.}
\label{tab:controls}
\begingroup
\setlength{\tabcolsep}{2pt}
\begin{tabular*}{\columnwidth}{@{\extracolsep{\fill}}lrrr@{}}
\toprule
Witness & B/key & Llama (\%) & Qwen (\%) \\
\midrule
\textbf{KeyWi} & 30 & 96.21 & \textbf{88.34} \\
16 band norms & 32 & 75.97 & 42.99 \\
32 band norms & 64 & 84.16 & 57.68 \\
Sign-aware bands & 32 & \textbf{96.28} & 77.45 \\
Hash-selected coordinates & 30 & 65.71 & 29.50 \\
Symmetric intervals & 30 & 92.74 & 76.33 \\
Remove coordinate bound & 30 & 93.52 & 85.26 \\
\bottomrule
\end{tabular*}
\endgroup
\end{minipage}}

\subsection{Witness Ablations at Fixed States}

Table~\ref{tab:controls} isolates three choices at the same storage budget. Hash-selected coordinates keep the dictionary and coefficient count fixed. Symmetric intervals keep the stored witness but discard the signed center at read time. Removing the coordinate bound changes only the certificate. Each change lowers certification.

\paragraph{Storage and certification.}
Finer bands help the norm witness, but the larger version still falls short of KeyWi on both models despite spending more bytes per key. The lower-rank KeyWi witness also exceeds the baseline while using a smaller storage budget. 

\paragraph{A stronger fixed-state control.}
Sign-aware bands nearly matches KeyWi on Llama in the fixed-state comparison, with no clear advantage for either witness. Its result on Qwen is weaker. The execution times diverge even where fixed-state certification is similar (Section~\ref{sec:witness-execution}).

The signed center governs which logit offsets are considered. The coordinate bound governs how those offsets become bounds on attention probabilities. Holding the read fixed separates these two sources of conservatism.

\twocolumn[
{\begin{minipage}{\textwidth}
\centering
\captionsetup{type=table}
\caption{\textbf{Answer quality on selected workloads.} Scores are on a 0--100 scale. $\Delta$ is KeyWi minus Band norms in score points. Bold marks the best score when methods differ and highlights the 32K common-word extraction drops.}
\label{tab:answer-main}
\centering
\begingroup
\setlength{\tabcolsep}{4pt}
\begin{tabular*}{\textwidth}{@{\extracolsep{\fill}}l*{8}{r}@{}}
\toprule
\raisebox{-.75\ht\strutbox}[0pt][0pt]{Workload} & \multicolumn{4}{c}{Llama-3.1-8B-Instruct} & \multicolumn{4}{c}{Qwen2.5-7B-Instruct} \\
\cmidrule(lr){2-5}\cmidrule(l){6-9}
 & BF16 & Band & KeyWi & $\Delta$ & BF16 & Band & KeyWi & $\Delta$ \\
\midrule
\multicolumn{9}{@{}l}{\textit{LongBench}} \\
HotpotQA & \textbf{47.06} & 47.05 & 47.00 & \(-0.05\) & 50.83 & 50.83 & \textbf{50.85} & \(+0.02\) \\
Qasper & 43.86 & \textbf{43.91} & 43.80 & \(-0.11\) & 44.83 & \textbf{45.02} & 44.78 & \(-0.24\) \\
GovReport & 33.86 & 33.76 & \textbf{33.98} & \(+0.22\) & 33.07 & 33.01 & \textbf{33.18} & \(+0.17\) \\
\addlinespace[2pt]
\multicolumn{9}{@{}l}{\textit{RULER}} \\
Common-word extraction (16K) & \textbf{91.80} & 91.40 & 91.60 & \(+0.20\) & 88.20 & 88.40 & \textbf{89.20} & \(+0.80\) \\
\textbf{Common-word extraction} (32K) & 56.00 & \textbf{61.00} & 56.80 & \(\mathbf{-4.20}\) & \textbf{70.00} & 69.60 & 68.80 & \(\mathbf{-0.80}\) \\
QA (16K) & 82.00 & 82.00 & 82.00 & \(0.00\) & 84.00 & \textbf{86.00} & 84.00 & \(-2.00\) \\
\bottomrule
\end{tabular*}
\endgroup
\end{minipage}}
\par\vspace{8pt}
]

\subsection{Answer Quality}

We score free-generation answers with QA F1 for HotpotQA and Qasper, ROUGE-L F1 for GovReport \citep{lin2004rouge}, and native RULER metrics. Scores stay close to Band norms across all LongBench tasks and most of the full evaluation. Table~\ref{tab:answer-main} includes the RULER cases that illustrate where quality is more sensitive to the choice of witness. BF16 provides an unquantized reference at the same context length.

Common-word extraction at the longest context shows the clearest degradation relative to Band norms. Both models lose ground, and the drop is larger on Llama. Relative to BF16 at the same length, the Llama point estimate is slightly higher with substantial uncertainty, whereas Qwen scores lower. BF16 itself also scores lower on this task at the longest context than at the intermediate length. The same-length comparisons help distinguish changes associated with the witness from the lower scores observed at longer contexts.

On Qwen's intermediate-length RULER QA task, KeyWi scores below Band norms and matches BF16. The paired evidence for a drop there is less conclusive than for common-word extraction at the longest context. The task-level comparisons use the same inputs for every method and keep related prompts together in resampling. The uncertainty estimates are descriptive and do not adjust for comparisons across workloads.

An attention certificate compares weights for one read under the current query and history. Answer quality also depends on quantized values, repeated restoration decisions, and prior generated tokens. Free generation measures their combined effect, including changes in when a request stops.

Prior work likewise finds task-specific sensitivity to cache compression \citep{chen2026pitfalls}. A task score summarizes complete answers and can mask textual differences. To trace a quality change to particular reads, one would need to rerun generation with controlled changes to the restoration decisions at those reads and compare the resulting answers.

\newpage

\subsection{Scope and Limitations}

The proof assumes valid norm bounds in real arithmetic. The fixed-state audit observed no unsafe accepts under the tested numerical tolerance. It checks the implementation on observed states, where roundoff and guards determine whether a computed certificate passes. Other numerical regimes could expose behavior outside that audit.

The execution study covers two grouped-query models, one 8-bit quantizer, and single-GPU, batch-one decoding. Both methods retain the original cache in pinned CPU memory and have similar peak GPU allocation. Restoration traffic in Table~\ref{tab:execution} counts bytes crossing from host to device during fallback. The bytes can include the same cache entries on several steps. A finer-grained fallback would move less data per rejection, changing how much a runtime gains from converting a rejection to an acceptance.

The same tolerance can lead to different rejection rates when the query distribution or quantization error changes. Those rates matter for deployment alongside context length, since each rejected read restores a larger prefix later in a long request. Concurrent requests and transfer overlap can change which operations lie on the critical path. The timings here measure that trade-off under the tested schedule. They quantify per-request latency in this setting. Throughput under concurrent serving remains an open question.

\section{Conclusion}\label{sec:conclusion}
KeyWi stores signed key residuals along directions that prefill queries use most. The current query combines those coefficients with bounds on rounding and omitted directions to certify a compressed read. Under a shared 8-bit cache and certificate, the resulting intervals let both models use the compressed cache more often, reducing restoration traffic and aggregate request time. The workload differences show where a tighter certificate pays for its own cost, and the long-context common-word extraction results show why answer quality still needs a separate evaluation.

\clearpage
\bibliography{references}
\bibliographystyle{icml2026}

\end{document}